\documentclass[journal]{IEEEtran}
\usepackage{amsmath,amssymb,amsfonts}
\usepackage{graphicx}
\usepackage{booktabs}
\usepackage{array}
\usepackage{subfig}
\usepackage{algorithm}
\usepackage{algpseudocode}
\usepackage{cite}

\usepackage[hidelinks]{hyperref}
\usepackage{newtxtext}
\makeatletter

\newtheorem{theorem}{Theorem}
\begin{document}
\nocite{*}
\flushbottom
\title{Collusion-Resistant Distributed Image Encryption for Mobile Edge Computing via Chaotic Proactive Secret Sharing}
\author{Xuan Huang,~\IEEEmembership{Member,~IEEE,} Houming Qiu, Ning Wang, and Yutian Wang}
\IEEEtitleabstractindextext{%
\begin{abstract}
Distributed image encryption is increasingly important in mobile edge computing (MEC), where sensitive visual data are processed and stored across mobile devices and edge nodes with heterogeneous trust, intermittent connectivity, and diverse resource constraints. These characteristics make centralized key storage vulnerable to single-point compromise and complicate threshold key recovery when nodes become unavailable or are compromised at different times. However, existing chaos-based image ciphers mainly emphasize statistical ciphertext properties, which are insufficient to protect the encryption key in such distributed settings. 
Meanwhile, threshold key-management schemes seldom address collusion, forged responses, and cross-epoch share accumulation within a unified design, leaving deployments vulnerable to undetected incorrect-key reconstruction and eventual key compromise. To address these challenges, this paper proposes a distributed image-encryption framework that integrates a two-dimensional Salomon-based chaotic map, 2D-SALCRE, with verifiable and proactive threshold key management. The encryption key is split into four components and shared over a prime field using Shamir sharing. Pedersen commitments enable noninteractive share verification, node-specific chaotic masks protect stored shares, and zero-constant-term renewal preserves the secret while preventing cross-epoch share accumulation. The recovered key drives a three-stage cipher of pixel permutation, XOR with high–low nibble exchange, and bidirectional diffusion. We formalize three security guarantees through games and reductions and derive computation, communication, and storage costs analytically. Experimental results show that 2D-SALCRE increases the average first Lyapunov exponent by 49.4\% over the original 2D Salomon map, while the cipher achieves near 8-bit entropy, adjacent-pixel correlation below 0.0015, and NPCR/UACI values close to random-image references.
\end{abstract}
}
\maketitle
\IEEEdisplaynontitleabstractindextext
\IEEEpeerreviewmaketitle
\section{INTRODUCTION}

\subsection{Background and Motivation}

Mobile edge computing (MEC) enables latency-sensitive image applications to process and store sensitive visual data close to end users. In a typical MEC deployment, mobile devices and edge nodes participate in distributed services under heterogeneous trust domains, resource constraints, and time-varying network conditions. Distributed image encryption is therefore needed to protect visual data and avoid concentrating the encryption key at a single point of compromise.
Coded distributed computing (CDC) was introduced to mitigate stragglers through structured redundancy \cite{ref1}, \cite{ref2}, and subsequent work added privacy and adversarial robustness \cite{ref3,ref4,ref5,ref6,ref7,ref8}. Nevertheless, privacy for a coded computation payload does not automatically protect the key of an image cipher. 
Moreover, temporary node unavailability and changes in node participation require key recovery to proceed with a sufficient subset of valid responses rather than waiting for all participants.A distributed image service therefore needs a key-management layer that remains secure when participants collude, return malformed values, or are compromised at different times.

A conventional single-node image cipher concentrates the complete encryption key at one location. Replicating that key across edge nodes improves availability but turns every replica into a single point of compromise. Threshold secret sharing offers a more appropriate boundary: fewer than $t$ participants obtain no information about the secret, whereas any $t$ valid participants can reconstruct it. 
The practical difficulty is that basic sharing alone neither authenticates responses nor limits the lifetime of leaked shares. 
These limitations are particularly important in long-lived MEC services, where nodes may remain deployed across multiple operational epochs, experience intermittent connectivity, and be compromised at different times. A secure design must therefore verify reconstruction responses and prevent shares collected in different epochs from accumulating into a valid threshold set.Recent distributed-security studies illustrate the importance of collusion-aware key management and verifiable computation \cite{ref9,ref10,ref11}, but they do not provide a lightweight integration of verifiable threshold recovery, proactive renewal, and chaos-based image encryption.

Chaotic ciphers are attractive for image processing because their state iterations, sorting, XOR, and modular operations map naturally to pixel arrays. Their empirical sensitivity and diffusion performance, however, must not be confused with a formal proof of security. We consequently assign different roles to the two layers. Shamir and Pedersen sharing provides threshold secrecy and share verifiability; proactive renewal limits mobile-adversary accumulation; 2D-SALCRE supplies node-specific stored-share masks and image-keystream generation. This separation makes the assumed security properties explicit and prevents statistical tests from being used as substitutes for cryptographic arguments.

\subsection{Problem Statement and Challenges}

We consider n mobile nodes that jointly protect a 256-bit image-encryption key. During each epoch, a probabilistic polynomial-time adversary may corrupt at most $t - 1$ nodes, read their local states, and control their protocol messages. Corrupted sets may change between epochs. The adversary may also observe public commitments, broadcast requests, and ciphertexts and may replay, drop, inject, or modify network messages. The design must address four challenges simultaneously.

First, threshold confidentiality must hold even when an adversary collects public verification material and masked local shares. Second, reconstruction must not silently accept a forged share: it must either recover the unique key or abort without producing an incorrect key. Third, shares collected in different epochs must remain incompatible, otherwise a mobile adversary can eventually assemble a threshold set. Fourth, these protections must introduce bounded communication and storage costs and must preserve the lightweight character of the image cipher. Meeting the first three goals with an unencrypted response channel is impossible if eavesdroppers can simply collect $t$ genuine shares; hence, confidentiality and authentication are required for share-distribution, response, and renewal channels.

\subsection{Contributions}

This paper makes three contributions.

\begin{itemize}
\item \textbf{A coding--cipher co-design framework.} We integrate Lagrange-coded subtasks, threshold key recovery, and chaotic image encryption into a unified workflow. Any $t$ verified nodes can recover the key without replicating the master key across edge nodes, improving availability and reducing single-point leakage risk.
\item \textbf{A verifiable, proactive key management mechanism with a three-stage image cipher.} Pedersen commitments detect forged shares before reconstruction, and zero-constant-term renewal prevents cross-epoch share accumulation while preserving the master key. The 2D-SALCRE mapping increases the average first Lyapunov exponent by 49.4\%, and the cipher achieves near-8-bit ciphertext entropy and stable plaintext sensitivity over 100,000 trials per image.
\item \textbf{A layered, proven security analysis framework.} We use security games and reductions to establish threshold confidentiality, verifiable reconstruction, and proactive-refresh security and explicitly distinguish information-theoretic secrecy, the discrete-logarithm assumption, and the heuristic assumption of chaotic masks.
\end{itemize}

Finally, the computation, communication, and storage costs of the proposed scheme are theoretically derived. Moreover, extensive experiments demonstrate the improved chaotic dynamics and strong encryption performance of 2D-SALCRE while validating the effectiveness of the proposed key-management protocol.

\subsection{Organization and Notations}

Section II reviews coded-computing privacy, secret sharing, and chaotic image encryption. Section III introduces the required folk. Section IV defines the system and threat models. Section V states the main results, Section VI gives the complete scheme, and Section VII contains the proofs. Section VIII evaluates dynamical, encryption, protocol, and robustness properties. Section IX concludes this paper. Table I summarizes the principal notation.

\begin{table}[!t]
\centering
\caption{Principal notation}
\label{tab:notation}
\scriptsize
\setlength{\tabcolsep}{3pt}
\renewcommand{\arraystretch}{1.12}
\begin{tabular}{@{}
  >{\centering\arraybackslash}p{0.18\columnwidth}
  >{\raggedright\arraybackslash}p{0.77\columnwidth}
@{}}
\toprule
Symbol & \multicolumn{1}{c}{Meaning} \\
\midrule
$n,t$ & Number of nodes and reconstruction threshold \\
$ID_i$ & Nonzero field element assigned to node $i$ \\
$q,\mathbb{Z}_q$ & 256-bit prime and its scalar field \\
$\mathbb{G},g,h$ & Prime-order group and independent generators \\
$k_l,F_l$ & $l$-th key component and its sharing polynomial \\
$\widetilde{F}_l$ & Blinding polynomial associated with $F_l$ \\
$C_{l,j}$ & Pedersen commitment to coefficient $j$ of $F_l$ \\
$K_i,\widetilde{K}_i$ & Genuine share and blinding share of node $i$ \\
$K'_i$ & Locally stored, chaotically masked genuine share \\
$\Phi,N_{\mathrm{it}}$ & 2D-SALCRE iteration rule and iteration count \\
$\mathrm{seed}_i,T_e$ & Node secret seed and epoch identifier \\
$M_{i,e}$ & 1024-bit binding mask for node $i$ in epoch $e$ \\
$\Omega$ & Set of at least $t$ verified reconstruction participants \\
$P,C$ & Plaintext and ciphertext images \\
\bottomrule
\end{tabular}
\end{table}

\section{RELATED WORK}

\subsection{Privacy Protection in Distributed Coded Computing}

CDC partitions a computation into encoded subtasks and disperses them across worker nodes, using controlled redundancy to make distributed execution resilient and efficient. One of its principal advantages is the mitigation of stragglers: a primary node can recover the overall result from a subset of responsive workers instead of waiting for the slowest nodes, thereby reducing tail latency. Polynomial codes and Lagrange-coded computing establish efficient recovery thresholds for distributed polynomial evaluation \cite{ref1}, \cite{ref2}, \cite{ref20}. Security extensions protect input data against colluding workers \cite{ref3}, support secret-sharing-based staircase codes \cite{ref4}, and accommodate arbitrary collusion patterns \cite{ref5}. Recent work further addresses multi-server federated learning with straggling links \cite{ref6}, verifiable computation of multiple functions \cite{ref7}, and generalized computation–communication tradeoffs \cite{ref8}.

CDC offers two benefits that are directly relevant to this work. First, threshold-based collection allows a task node to stop after the first $t$ valid responses instead of waiting for all participants, which naturally accommodates unavailable or slow edge nodes. Second, its collusion-aware design discipline shows how redundancy and verification can be jointly engineered against malicious or colluding participants. Our setting nevertheless differs in the protected object: the nodes must recover an encryption key without exposing it to a coalition or accepting forged key material, and the decoding rule is Lagrange interpolation over key shares rather than recovery of a coded computation. Secure outsourcing and distributed key-management studies \cite{ref9,ref10,ref11} reinforce the need for explicit trust boundaries. The proposed protocol therefore borrows the threshold-recovery and collusion-aware perspective of CDC without claiming to solve coded computation itself.

\subsection{Secret Sharing, VSS, and Proactive Security}

Shamir sharing gives information-theoretic confidentiality to any set smaller than the threshold \cite{ref12}. Feldman VSS adds public verification but exposes a commitment to the secret constant term \cite{ref13}. Instead, the Pedersen VSS uses an independent blinding polynomial that is perfectly hiding and computationally binding under the discrete-logarithm assumption \cite{ref14}. These properties match our requirement that public commitments reveal no key component and that a malicious node cannot substitute a different accepted share.

Proactive secret sharing addresses compromise over long system lifetimes. Herzberg et al. introduced periodic renewal with zero-constant-term update polynomials \cite{ref15}, building on the mobile-adversary model of Ostrovsky and Yung \cite{ref16}. CHURP supports dynamic committees \cite{ref17}, COBRA integrates dynamic proactive sharing with confidential Byzantine fault-tolerant services \cite{ref18}, and recent large-scale constructions reduce sharing costs \cite{ref19}. These protocols also show that proactive security is not obtained by changing a mask alone: the underlying polynomial shares must be refreshed and old local state must be erased. Our initializer-assisted renewal adopts that principle with O(n) point-to-point messages per epoch, while leaving dealerless committee migration as future work.

\subsection{Chaotic Image Encryption}

Chaotic image encryption originated with two-dimensional map-based symmetric ciphers \cite{ref22}, and Salomon’s multimodal function later supplied a useful nonlinear structure for map construction \cite{ref21}. Modern schemes combine permutation and diffusion with coupled maps, neuron models, spatiotemporal systems, and finite-precision enhancements \cite{ref24,ref25,ref26,ref27,ref28,ref29,ref30}, \cite{ref32,ref33,ref34}. The original 2D Salomon map \cite{ref25} and coupled logistic systems \cite{ref26} motivate the map design considered here, while recent industrial-IoT, video, and parallel image ciphers illustrate continued interest in efficient chaotic folk \cite{ref27,ref28,ref29,ref30}.

Two cautions are essential. Finite-precision arithmetic can collapse an apparently chaotic trajectory into a short cycle, so dynamical evaluation must include implementation precision \cite{ref24}. Additionally, near-ideal entropy, NPCR, UACI, or NIST statistics do not by themselves establish resistance to cryptanalysis. Empirical security analyses have broken chaos-based ciphers that performed well on such metrics \cite{ref23}, \cite{ref31}. We therefore report statistical results as implementation evidence and place key confidentiality, share verification, and proactive security in a separate game-based framework.

\section{PRELIMINARIES}

\subsection{The 2D-SALCRE Chaotic Map}

Let $\Phi$ denote the 2D-SALCRE map. Its state at iteration $n$ is $(x_{n},y_{n})\in[0,1)^{2}$, and its control parameters satisfy $a,b\in(0,10)$. Update
\begin{equation}
\begin{cases}
\begin{aligned}
x_{n+1} &= \biggl( (1+a)10^{a}
-\cos\left(\dfrac{a\pi^2\sqrt{x_n^2+y_n^2}}{a+x_n y_n}\right) \\
&\quad + (1+a)10^{b}\sqrt{x_n^2+y_n^2} \biggr) \bmod 1, \\[4pt]
y_{n+1} &= \biggl( (1+b)10^{b}
-\cos\bigl(b\pi^2 x_{n+1}(b-y_n)\bigr) \\
&\quad + (1+b)10^{a}\sqrt{x_{n+1}^2+y_n^2} \biggr) \bmod 1,
\end{aligned} \\[4pt]
\end{cases}
\end{equation}
where $a,b$ $\in (0,10)$.

The exponential terms sustain oscillation, the parameters and states are bidirectionally coupled, and the denominator $a + x_{n}y_{n}$ produces a singularity-like nonlinear response without division by zero due to $a + x_{n}y_{n} > a > 0$. For dynamical analysis, let $J_n$ be the Jacobian of $\Phi$ at $(x_{n},y_{n})$. QR decomposition of the Jacobian product yields the two Lyapunov exponents.
\vspace{-6pt}
\begin{equation}
\lambda_{r}=\lim_{N\to\infty} \frac{1}{N}\sum_{n=1}^{N} \ln\left| \mu_{r,n} \right|,
\end{equation}
where $r\in\{1,2\}$, and $\mu_{r,n}$ denotes the r-th diagonal factor obtained from the QR-based Lyapunov calculation. Section VIII presents the resulting empirical dynamics, finite-precision period lengths, and key sensitivity tests.

\subsection{Shamir Sharing and Pedersen VSS}

A degree$(t-1)$ Shamir polynomial over $Z_q$ is written $F(x)=k+c_1x+\cdots+c_{t-1}x^{t-1}$, where $F(0)=k$. Any t evaluations determine $F$ uniquely, while fewer than $t$ evaluations leave $k$ information-theoretically undetermined \cite{ref12}. For each $F$, Pedersen VSS samples a blinding polynomial $\tilde{F}$ of the same degree and publishes $C_j=g^{c_j}h^{d_j}$, where $d_j$ is the corresponding blinding coefficient. A claimed pair $(F(ID_i),\tilde{F}(ID_i))$ is valid if and only if
\begin{equation}
g^{F\left( ID_{i} \right)}h^{\tilde{F}\left( ID_{i} \right)}=\prod_{j=0}^{t-1} C_{j}^{ID_{i}^{j}}.
\end{equation}

The commitments are perfectly hiding because the blinding coefficients are uniform. They are computationally binding since two distinct accepted openings yield a discrete-logarithm relation between $g$ and $h$ \cite{ref14}.

\subsection{Proactive Secret Sharing}

Proactive renewal changes shares without changing their constant-term secret. In epoch $e$, the dealer samples $\Delta_{l,e}(x)=xR_{l,e}(x)$, where $R_{l,e}$ has degree at most $t-2$, and updates.
\begin{equation}
F_{l,e}\left( x \right)=F_{l,e-1}\left( x \right)+\Delta_{l,e}\left( x \right) \pmod{q},
\end{equation}
where $l\in\{1,2,3,4\}$ and $\Delta_{l,e}(0)=0$, all four key components remain unchanged. Shares from different epochs lie on different random polynomials and cannot be pooled as evaluations of one polynomial. Secure erasure of superseded shares and update to the current commitments are necessary parts of this guarantee \cite{ref15}, \cite{ref16}.

\section{SYSTEM MODEL AND THREAT MODEL}

\subsection{System Model}

The MEC system comprises a trusted initializer, $n$ shareholder nodes $N_1, \dots, N_n$, and a task node hosted at an MEC edge server. Shareholders reside on mobile devices or nearby edge hosts, such as smart cameras, gateways, and terminals, and may disconnect temporarily. The initializer performs setup and epoch renewal but not ordinary reconstruction.

During the epoch $e$, the node $i$ holds a unique 64-bit identifier $ID_i \in \mathbb{Z}_q$ and private 128-bit seed $\mathit{seed}_i$. Public parameters comprise $\Phi$, $N_{it}$, $\mathbb{Z}_q$, $G$, $g$, $h$, SHA-256, and SHAKE256. The 256-bit master key $K_{full}$ comprises four 64-bit components independently shared over $\mathbb{Z}_q$.

Task requests bind a task identifier, current epoch $T_e$, fresh nonce, and authentication tag; response and renewal channels provide confidentiality and authentication (e.g., AEAD with epoch/nonce binding). Each shareholder derives its mask and recovers its genuine share locally; neither its seed nor mask reaches the task node. Any $t$ current verified shareholders can reconstruct the key, whereas fewer than $t$ valid responses cause a safe abort. Ciphertext may be replicated in MEC storage or transmitted between edge entities. Node mobility concerns location, connectivity, and availability, unlike the mobile adversary whose set changes across epochs. Section VIII-C emulates these logical roles on one workstation, not a physical mobile deployment.

\subsection{Adversary Model and Assumptions}

The adversary $\mathcal{A}$ is a probabilistic polynomial-time and malicious. Within any epoch, it controls at most $t-1$ shareholder nodes and obtains their complete current local states. It may choose different corrupted sets in different epochs, observe all public values, and replay, alter, inject, or suppress messages. It cannot break the AEAD channel, solve distinct logarithms in $G$, or corrupt the initializer. The security parameter is $\lambda=128$, and $q$ is approximately 256 bits.

Three assumptions are used explicitly. First, the discrete-logarithm problem in G is computationally hard. Second, SHA-256 and SHAKE256 are modeled as collision-resistant and pseudorandom functions with domain separation. Third, for unknown $seed_i$ and distinct $(ID_i,T_e)$, the quantized chaotic state used to derive a mask is computationally indistinguishable from an independent random string. The third assumption is heuristic and is not inferred from NIST tests; it affects stored-share masking, not the information-theoretic threshold secrecy of genuine Shamir shares.

\subsection{Design Goals}

The protocol targets four properties: (G1) no coalition of at most $t-1$ nodes in an epoch learns the master key; (G2) a reconstruction session either outputs the unique correct key after verifying at least t shares or aborts without outputting an incorrect key; (G3) expired shares and masks give no additional advantage against a later epoch; and (G4) storage, communication, and computation remain explicit functions of $n$, $t$, and the image size. Availability is required only when at least $t$ honest and current responses are obtainable; otherwise, safe abort is the intended behavior.

\section{MAIN RESULTS}

The protocol has three security results. They are stated here to separate the guarantees from the implementation details in Section VI. Fig. 1 shows the end-to-end relation among verifiable setup, secure distribution, reconstruction, refresh, and image encryption.

\begin{figure*}[!t]
\centering
\includegraphics[width=\textwidth]{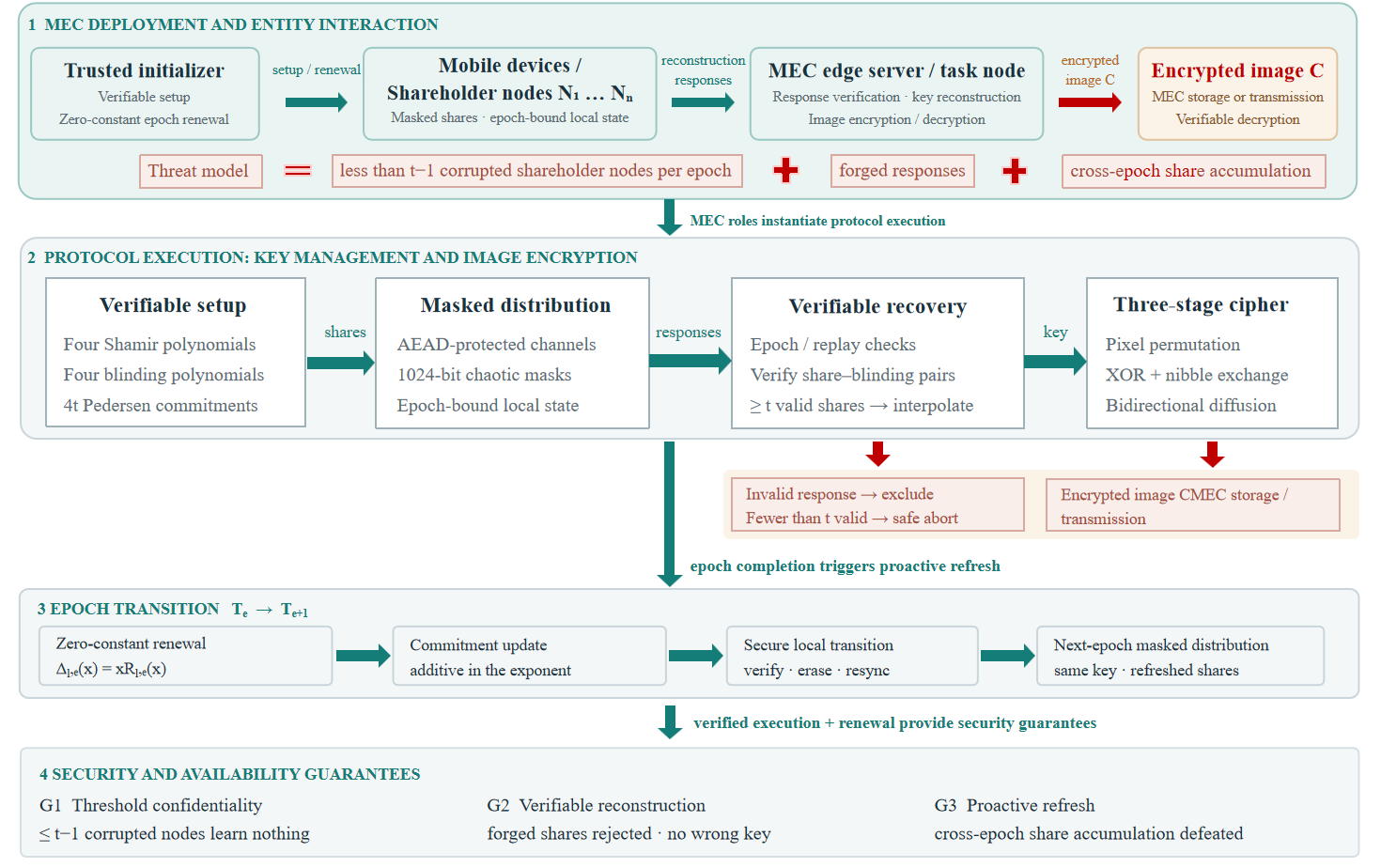}
\caption{An illustration of the proposed MEC-oriented distributed image encryption framework. A trusted initializer distributes Pedersen-verifiable masked shares to mobile shareholder nodes and periodically renews them. Upon a request, at least t verified responses enable the MEC task node to reconstruct the key and encrypt the image using 2D-SALCRE. Invalid responses are excluded, fewer than t responses cause abort, and epoch renewal refreshes shares without changing the key, achieving threshold confidentiality, verifiable reconstruction, and proactive security.}
\label{fig:overview}
\end{figure*}

\begin{theorem}[Threshold confidentiality]
Under the assumptions in Section IV-B, any PPT adversary that corrupts at most $t-1$ nodes per epoch has negligible advantage in distinguishing shares of a chosen master key from shares of an independent random 256-bit string, even when given all public commitments and protocol transcripts.
\end{theorem}

\noindent\emph{Intuition.} Fewer than t Shamir evaluations leave every constant term undetermined. Pedersen commitments are perfectly hidden, and the chaotic layer is only an additional mask on stored shares; it is not the source of threshold secrecy.

\begin{theorem}[\textbf{Verifiable reconstruction}]
If Pedersen commitments are binding, a reconstruction session with at least $t$ valid current responses returns the unique master key. A session with fewer than $t$ valid responses or an inconsistent claimed share rejects the invalid response and aborts if the threshold cannot be met. Except with negligible probability, it never outputs an incorrect key.
\end{theorem}

\noindent\emph{Intuition.} A different accepted opening of the same commitment yields the distinct logarithm of $h$ with respect to $g$. Verification occurs before interpolation, so invalid values are not allowed to contaminate the reconstructed key.

\begin{theorem}[\textbf{Proactive refresh security}]
Against a mobile adversary limited to at most $t - 1$ corruptions per epoch, zero-constant-term renewal, current-commitment verification, confidential refresh channels, and secure erasure reduce cross-epoch security to the single-epoch confidentiality game.
\end{theorem}

\noindent\emph{Intuition.} Renewal preserves the secret but randomizes every nonconstant polynomial coefficient. Shares from different epochs therefore cannot be combined as points on one polynomial, while expired masked states are erased.

\section{PROPOSED 2D-SALCRE SCHEME}

\subsection{Architecture Overview}

Setup operates over the scalar field $Z_q$ of an elliptical curve group $G$ whose order $q$ has approximately 256 bits. Key Components
\begin{equation}
K_{full}=x'_{0}\|y'_{0}\|a\|b=k_{1}\|k_{2}\|k_{3}\|k_{4},
\end{equation}
where each $k_l$ is encoded as a 64-bit integer and then embedded in $Z_q$. The initializer generates four sharing polynomials and their blinding counterparts, publishes the commitments, and privately distributes the corresponding share pairs. Each node masks its genuine share for local storage. During reconstruction, a node derives the current mask, recovers its genuine share, and returns the genuine–blinding pair over a confidential and authenticated channel. The task node verifies before interpolation.

For example,when $t=3$ and $n=5$: Nodes $N_1,\ldots,N_5$ receive identifiers $1,\ldots,5$. Any three current and verified nodes can serve as $\Omega$. Nodes $N_4$ and $N_5$ may be unavailable without preventing reconstruction by $\{N_1,N_2,N_3\}$. The deployment uses a 256-bit $q$; the smaller $F_{17}$ arithmetic below is used only to make the calculations inspectable.

\subsection{Verifiable Key-Share Generation}

\begingroup
\predisplaypenalty=0\relax
For each $l\in\{1,2,3,4\}$, the initializer constructs a sharing polynomial $F_{l}$ with a constant term $k_{l}$ and an independent blinding polynomial $\tilde{F}_{l}$ by sampling their coefficients as follows:
\begin{equation}
\begin{aligned}F_{l}(x)&=k_{l}+\sum_{j=1}^{t-1}c_{l,j}x^{j}\!\pmod{q},\\ \tilde{F}_{l}(x)&=\sum_{j=0}^{t-1}d_{l,j}x^{j}\!\pmod{q},\end{aligned}
\end{equation}
\endgroup
where $c_{l,j}$ and $d_{l,j}$ are the uniform field elements and $k_l=F_l(0)$. It then publishes
\begin{equation}
C_{l,j}=g^{c_{l,j}}h^{d_{l,j}},
\end{equation}
where $j\in\{0,\ldots,t-1\}$, $l\in\{1,2,3,4\}$, with $c_{l,0}=k_l$. There are exactly $4t$ commitments. Node $i$ receives the four-component genuine $K_i$ and blinding shares $\tilde{K}_i$:
\begin{equation}
\begin{aligned}K_{i}&=\left(F_{1}(ID_{i}),\ldots,F_{4}(ID_{i})\right),\\ \tilde{K}_{i}&=\left(\tilde{F}_{1}(ID_{i}),\ldots,\tilde{F}_{4}(ID_{i})\right).\end{aligned}
\end{equation}

To establish node-specific binding in the epoch $e$, we define
\begin{equation}
S_{i,e}=Q_{256}\left( \Phi^{N_{it}}\left( H\left( ID_{i}\|seed_{i}\|T_{e} \right) \right) \right),
\end{equation}
where $H$ is SHA-256 and $Q_{256}$ converts the final chaotic state into a 256-bit string. The required 1024-bit mask is derived through domain-separated expansion:
\begin{equation}
M_{i,e}=\mathrm{SHAKE256}(\text{2D-SALCRE-MASK}\!\|\!ID_{i}\!\|\!T_{e}\!\|\!S_{i,e},1024),
\end{equation}
where the final argument specifies the output length in bits. The stored masked share is given by
\begin{equation}
K'_{i,e}=K_{i,e}\oplus M_{i,e}.
\end{equation}
The expansion in (10) resolves the length mismatch between a 256-bit chaotic state and a 1024-bit share; it does not claim that SHAKE256 increases the entropy of an already compromised seed.

Worked example: In $F_{17}$, let $F_1(x)=3+4x+2x^2$ $\tilde{F}_1(x)=5+x+3x^2$ Table II gives the evaluations. The secret component is $F_1(0)=3$. The same procedure is independently applied to the other three components, giving 12 commitments when $t=3$ in the real protocol.

\begin{table}[!t]
\centering
\caption{Illustrative share evaluations over $F_{17}$}
\label{tab:share}
\scriptsize
\setlength{\tabcolsep}{2pt}
\renewcommand{\arraystretch}{1.15}
\begin{tabular}{@{}
  >{\centering\arraybackslash}p{0.12\columnwidth}
  >{\centering\arraybackslash}p{0.20\columnwidth}
  >{\centering\arraybackslash}p{0.20\columnwidth}
  >{\centering\arraybackslash}p{0.42\columnwidth}
@{}}
\toprule
$ID_i$ & $F_1(ID_i)$ & $\widetilde{F}_1(ID_i)$ & Role in example \\
\midrule
1 & 9  & 9 & Reconstruction participant \\
2 & 2  & 2 & Reconstruction participant \\
3 & 16 & 1 & Reconstruction participant \\
4 & 0  & 6 & Standby node \\
5 & 5  & 0 & Standby node \\
\bottomrule
\end{tabular}
\end{table}

\subsection{Share Distribution and Local Storage}

The initializer sends $(K_i,\tilde{K}_i,seed_i)$ privately to node $i$ and publishes the commitment vector and current epoch. Node $i$ computes $K'_{i,0}$ using (9)--(11), stores $K'_{i,0}$, $\tilde{K}_i$, $seed_i$, and $ID_i$, and securely deletes the unmasked $K_i$ received during setup. The minimum secret local state is expressed as follows:
\begin{equation}
B_{node}=1024+1024+128+64=2240~\text{bits}=280~\text{bytes},
\end{equation}
excluding public parameters, AEAD keys, implementation metadata, and reputation state. For compressed 33-byte P-256 points, the public commitment vector occupies approximately $132t$ bytes,which is 396 bytes at $t=3$.

Worked example: $N_2$ receives genuine component 2 and blinding component 2 for the first polynomial. It does not store the toy value 2 in plaintext in the actual protocol; it stores the corresponding component of $K'_2$ after XOR with its 1024-bit mask. The blinding share remains available so that the task node can verify the response against public commitments.

\begin{algorithm}[!t]
\caption{Verifiable Share Generation and Distribution}\label{alg:dist}
\begin{algorithmic}[1]
\Require $K_{full}$, $(t,n)$, $q$, $g$, $h$, $\{ID_i\}$ , $\{seed_i\}$, and epoch $T_e$.
\Ensure Public commitments $\{C_{l,j,e}\}$ and node records $\{K'_{i,e},\tilde{K}_{i,e},ID_i,seed_i,T_e\}$.
\State Split $K_{full}$ into four 64-bit components $k_1,\ldots,k_4$.
\For{$l=1$ to $4$}
\State Sample degree-(t-1) polynomials $F_{l,e}$ and $\tilde{F}_{l,e}$ with $F_{l,e}(0)=k_l$.
\State Compute and publish $C_{l,j,e}$ $j=0,\ldots,t-1$ using Equation (7).
\EndFor
\For{each node $N_i$}
\State Evaluate $K_{i,e}$ $\tilde{K}_{i,e}$ using Equation (8).
\State Send $(K_{i,e},\tilde{K}_{i,e})$ to $N_i$ over an AEAD-protected channel.
\State Derive $S_{i,e}$ $M_{i,e}$ using (9) and (10).
\State Store $K'_{i,e}=K_{i,e}\oplus M_{i,e}$, $\tilde{K}_{i,e}$, $ID_i$, $seed_i$ and $T_e$ erase unmasked local copies.
\EndFor
\State \Return the public commitments and node records.
\end{algorithmic}
\end{algorithm}

\addtolength{\topskip}{-6.0pt}
\subsection{Response Collection and Verifiable Reconstruction}

On an authenticated request $(\mathit{task\_ID}, T_e, \mathit{nonce})$, each current node verifies the task identifier, epoch, nonce freshness, and authentication, derives $M_{i,e}$ using (9)--(10), computes $K_{i,e} = K_{i,e}' \oplus M_{i,e}$ locally, and returns $(ID_i, K_{i,e}, \tilde{K}_{i,e}, T_e, \mathit{nonce})$ over the protected channel. It then erases the temporary genuine share. The task node receives neither the private seed nor mask and performs no unmasking.

The task node rejects duplicate identifiers, stale epochs, repeated nonces, and authentication failures. For each remaining response and component $l \in \{1,2,3,4\}$, it checks the share--blinding pair against current commitments:
\begin{equation}
\label{eq:commit_check}
g^{K_{i,e,l}} h^{\tilde{K}_{i,e,l}} \stackrel{?}{=} \prod_{j=0}^{t-1} C_{l,j,e}^{ID_i^j},
\end{equation}
Only responses whose four component pairs pass enter $\Omega$. Given at least $t$ valid responses with distinct current identifiers, each key component is reconstructed as
\begin{equation}
\label{eq:lagrange_recon}
k_l = \sum_{i\in\Omega} K_{i,e,l}
\prod_{\substack{j\in\Omega\\ j\neq i}}
\frac{-ID_j}{ID_i - ID_j}
\pmod{q},
\end{equation}
where $l\in\{1,2,3,4\}$.
Field inversion modulo $q$ yields four 64-bit components, concatenated as $K_{full}$ for the image cipher. Temporary shares and key material are erased after use. If fewer than $t$ valid responses remain, the task node aborts without outputting a candidate key; therefore, malformed responses cannot contaminate interpolation.

Worked example: Using $\Omega=\{1,2,3\}$ in Table II, the Lagrange coefficients at zero are $L_1(0)=3$, $L_2(0)=14$, and $L_3(0)=1$ modulo 17. Hence
\begin{equation}
3\cdot9+14\cdot2+1\cdot16=71\equiv3 \pmod{17},
\end{equation}
which recovers $F_1(0)$. Repeating (14) for all four components reconstructs the complete key.

\subsection{Malicious-Node Detection and Proactive Update}

A response that fails AEAD verification is discarded as a channel error or forgery. A response that passes channel authentication but fails (13) is cryptographic evidence of an invalid share pair; the corresponding node is excluded from that reconstruction and may be quarantined pending further checks. Reputation scoring is secondary and is never a substitute for verification.

At the epoch $e$, the initializer samples four renewal polynomials and blinding counterparts:
\begin{equation}
\begin{cases}
\begin{aligned}
&\Delta_{1,e}(x) = x R_{1,e}(x), \\
&\tilde{\Delta}_{1,e}(x) = x \tilde{R}_{1,e}(x), \\
&\deg R_{1,e},\; \deg \tilde{R}_{1,e} \le t-2.
\end{aligned}
\end{cases}
\end{equation}

The public commitments are updated additively in the exponent:
\begin{equation}
C_{l,j,e}=C_{l,j,e-1} g^{\delta_{l,j,e}}h^{\tilde{\delta}_{l,j,e}}.
\end{equation}

Worked example: Let $\Delta_{1,1}(x)=x+2x^2$ over $F_{17}$. Then $F_{1,1}(x)=3+5x+4x^2$, and the secret remains 3. If $N_1$ changes its submitted genuine share from 9 to 10 while retaining the old blinding value, the verification equation for the altered commitment opening fails. After renewal, the new evaluations are 12, 12, 3, 2, and 9 at IDs $1,\ldots,5$, respectively; interpolation with nodes 1, 2, and 3 again returns 3.

\begin{algorithm}[!t]
\caption{Verifiable Reconstruction and Proactive Refresh}\label{alg:recon}
\begin{algorithmic}[1]
\Require Responses from nodes, public commitments, threshold t, epoch $T_e$, and refresh randomness.
\Ensure Recovered $K_{full}$ or aborted $\bot$; verified next-epoch shares and commitments.
\State Each $N_i$ checks the request nonce and $T_e$, unmasks $K_{i,e}$ locally, and returns $(K_{i,e},\tilde{K}_{i,e})$ through an AEAD-protected channel.
\State The task node initializes $\Omega\leftarrow\emptyset$.
\For{$each received response$}
\State Reject stale, replayed, duplicate, or wrongly indexed responses.
\State Verify the share–blinding pair using (13).
\State Add $i$ to $\Omega$ if verification succeeds; otherwise, mark the response invalid.
\EndFor
\If{$|\Omega|<t$} \State \Return $\bot$ and retain no reconstructed key. \EndIf
\State Recover $K_{\mathrm{full}}$ using (14).
\State Sample renewal polynomials using Equation (16).
\State Send renewal shares via the AEAD channels.
\State Update shares and commitments by (4) and (17).
\State Verify shares, erase old state, and resynchronize.
\State return $K_{\mathrm{full}}$ and next-epoch state.
\end{algorithmic}
\end{algorithm}

\addtolength{\topskip}{6.0pt}
\subsection{Three-Stage Image Encryption With Shared Key}

The task node hashes the recovered master key and parses the digest into four 64-bit integers $C_1,\ldots,C_4$. It normalizes $x_0,y_0\in[0,1)$ and $a,b\in[0.1,10)$. For a $M\times N$ grayscale image $P$, the normalized mean is given by
\begin{equation}
\begin{aligned}
&H_{img} = \frac{1}{MN\cdot255}
    \sum_{i=1}^{M}\sum_{j=1}^{N}P(i,j), \\
&N_{offset} = \lfloor 1000H_{img}\rfloor + 1000.
\end{aligned}
\end{equation}

The offset is included in the authenticated ciphertext header, allowing decryption without prior plaintext knowledge. After discarding $N_{offset}$ transient states, the cipher performs the following three stages.

Stage 1—pixel permutation. Sort the quantized x-state sequence and use the resulting index map Idx to permute P:
\begin{equation}
P_{1}\left( i,j \right)=P\left( Idx\left( i,j \right) \right),
\end{equation}
where $1\le i\le M$, $1\le j\le N$.

Stage 2—XOR and nibble exchange. Quantize the y-state sequence as $Y_q(k)=\lfloor y_k\,10^{16}\rfloor\bmod 256$ and compute
\begin{equation}
\begin{aligned}
&P_{2,\mathrm{temp}}(k) = P_1(k)\oplus Y_q(k),\\
&P_2(k) = 16(p\bmod 16)+\lfloor p/16\rfloor,
\end{aligned}
\end{equation}
where $p=P_{2,\mathrm{temp}}(k)$ and $k\in\{1,\ldots,MN\}$. The nibble exchange is self-inverse.

Stage 3—Bidirectional diffusion. Two interleaved chaotic streams are quantized $S_1(k),S_2(k)\in[0,255]$. Hash-derived start values  $R_F$ and $R_C$ are bound to the intermediate images. With $P_3(0)=R_F$ and $P_4(MN+1)=R_C$,
\begin{equation}
P_{3}\left( k \right)=\left( P_{3}\left( k-1 \right)+S_{1}\left( k \right)+P_{2}\left( k \right) \right)\bmod 256,
\end{equation}
where $k=1,\ldots,MN$, and
\begin{equation}
P_{4}\left( k \right)=\left( P_{4}\left( k+1 \right)+S_{2}\left( k \right)+P_{3}\left( k \right) \right)\bmod 256,
\end{equation}
where $k=MN,\ldots,1$. The ciphertext is $C=P_4$. Decryption applies the inverse diffusion, inverse XOR and nibble exchange, and inverse permutation in reverse order. Fig. 2 combines the three-stage process with the bidirectional-diffusion example.

\begin{figure}[!t]
\centering
\vspace{-4pt}
\subfloat[Encryption process and key-stream generation]{\includegraphics[width=\columnwidth]{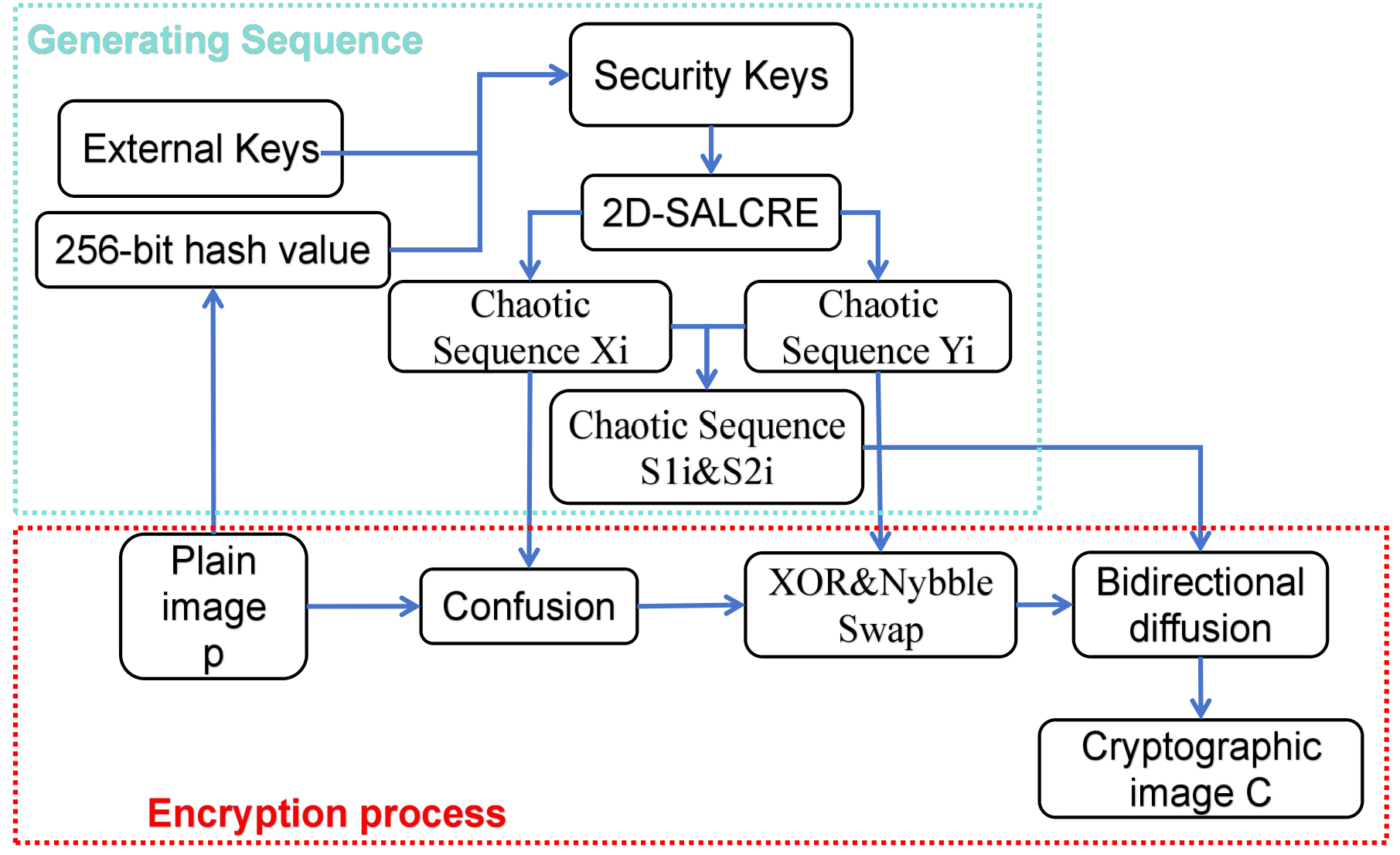}}\\
\subfloat[Bidirectional-diffusion example]{\includegraphics[width=\columnwidth]{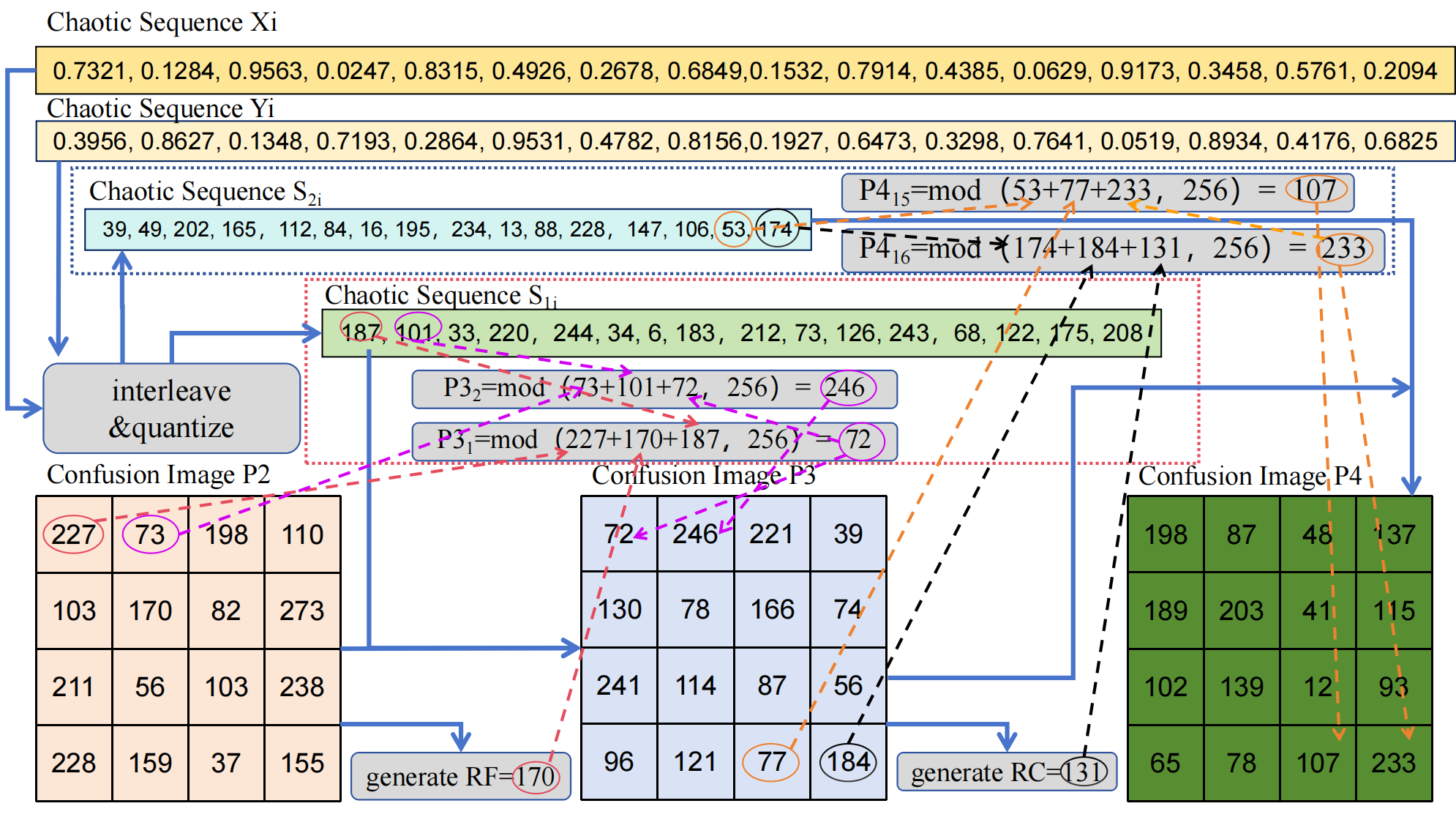}}
\setlength{\belowcaptionskip}{-6pt}

\caption{Three-stage image encryption process and bidirectional diffusion example.}
\label{fig:enc}
\end{figure}

Worked example: For a $2\times2$ toy image $[[10,20],[30,40]]$, suppose the permutation order is $[4,2,1,3]$ and the XOR stream is $[5,7,9,11]$. The permuted vector $[40,20,10,30]$ becomes $[45,19,3,21]$ after XOR, and nibble exchange yields $[210,49,48,81]$. Forward diffusion with $S_1=[1,2,3,4]$ and $R_F=0$ gives $[211,6,57,142]$. A backward pass with $S_2=[4,3,2,1]$ and $R_C=0$ produces the final vector $[170,211,202,143]$. These values illustrate reversibility only; they are not outputs of the real chaotic generator.

\subsection{Scalability Analysis}
\label{sec:analytical_complexity}

Let $Q=HW$ be the pixel count, $n$ the number of shares, $t$ the threshold, and $N_{it}$ the masking iterations at node $i$; $O(\cdot)$ denotes big-$O$ notation. Table~\ref{tab:core_complexity} summarizes the dominant costs with fixed field/group constants suppressed.

Chaotic generation, XOR, nibble exchange, and bidirectional diffusion cost $O(Q)$, whereas sorting costs $O(Q\log Q)$ time and $O(Q)$ index memory. Decryption has the same asymptotic cost, giving an overall cipher complexity of $O(Q\log Q)$ time and $O(Q)$ auxiliary memory; diffusion remains sequential. Verifying $t$ candidates costs $O(t^2)$ group operations, and Lagrange reconstruction costs $O(t^2)$ field operations, with group exponentiations dominating verification. Setup and Proactive Refresh cost $O(nt)$, use $O(n)$ confidential messages, and store $O(t)$ commitments. Chaotic masking adds $O(N_{it})$ local work. Thus, sorting and Pedersen verification are the respective asymptotic and protocol bottlenecks; these bounds do not imply practical latency.

These properties provide a clear basis for evaluating distributed key management in MEC: response collection requires only $t$ accepted unicasts, whereas setup and renewal require $O(n)$ confidential messages. Nevertheless, these analytical costs do not by themselves establish end-to-end latency under wireless access, node mobility, or intermittent connectivity.

\begin{table}[!htbp]
\centering
\small
\setlength{\tabcolsep}{2pt}
\caption{Core Analytical Complexity of the Proposed Framework}
\label{tab:core_complexity}
\begin{tabular}{@{}p{0.29\columnwidth}p{0.18\columnwidth}p{0.45\columnwidth}@{}}
\toprule
Module & Time complexity & Dominant cost or bottleneck \\
\midrule
Chaotic-sequence generation & $O(Q)$ & Chaotic iteration and quantization \\
Pixel sorting and permutation & $O(Q\log Q)$ & $O(Q)$ index memory; principal asymptotic bottleneck \\
XOR,nibble exchange,and bidirectional diffusion & $O(Q)$ & Sequential dependence in bidirectional diffusion \\
Complete image cipher & $O(Q\log Q)$ & $O(Q)$ auxiliary memory \\
Verification of $t$ candidates and key reconstruction & $O(t^2)$ & Group exponentiations are the main additional cost \\
Setup and Proactive Refresh & $O(nt)$ & $O(n)$ confidential messages; $O(t)$ commitment storage \\
\bottomrule
\end{tabular}
\end{table}
\vspace{-8pt}

\subsection{Scalability Analysis}

Start requires $O(n)$ confidential deliveries and $4t$ public commitments. A responding node performs O($N_{it}$) chaotic iterations, O(1) hash expansion, and O(1) share serialization. Verification of all four components at the task node requires O(t) group exponentiations per candidate share, and interpolation requires $O(t^2)$ field operations in its direct form. Request flooding costs $O(nd)$ edge transmissions for average degree $d$, gossip costs $O(n\log n)$ with high probability, and tree overlay costs $O(n)$. Response collection needs only accepted unicasts. Renewal requires $O(n)$ confidential messages per epoch and updates $4(t-1)$ commitments.

Worked example: With $n=5$, $t=3$, $d=2$, flooding has $O(nd)=10$ an edge-transmission scale, while only three valid responses are needed. Setup publishes 12 commitments, and each renewal updates 8 commitments because the constant-term commitments remain unchanged. These are operation counts, unmeasured network latency.

\section{SECURITY ANALYSIS}

\subsection{Proof of Theorem 1: Threshold Confidentiality}

Consider Game $\mathrm{Conf}_{\mathcal{A}}(\lambda)$. The adversary chooses two master keys $K_0$ and $K_1$ of equal format. The challenger samples $b\leftarrow\{0,1\}$, runs setup for $K_b$, publishes all commitments and public parameters, and answers distribution, reconstruction, and renewal queries. For every epoch $e$, $\mathcal{A}$ may corrupt a set $C_e$ with $|C_e|\le t-1$ and receives the current local states of $C_e$. At the end, $\mathcal{A}$ outputs $b'$; its advantage is $|\Pr[b'=b]-1/2|$.

Hybrid $H_0$ is the real game. In $H_1$, every mask $M_{i,e}$ derived from an uncorrupted seed is replaced by an independent, uniform 1024-bit string. Domain separation makes inputs for distinct ($ID_i$,$T_e$) disjoint. Indistinguishability between H\_0 and H\_1 follows from the chaotic mask and SHAKE256 pseudorandomness assumptions by a standard hybrid replacement. For corrupted nodes, the adversary already knows their seeds and current shares, so this replacement does not remove any information available through corruption.

In H\_1, each masked share of an uncorrupted node is an independent one-time-pad encryption of the genuine share. The public Pedersen commitments are perfectly hidden: for every candidate coefficient vector, there exists a unique blinding vector producing the same commitments, and the blinding polynomials are uniform. Consequently, the commitments alone do not change the distribution of the key components. Authenticated confidential channels additionally prevent a passive transcript observer from obtaining genuine response shares.

Finally, for each component $l$, the adversary obtains at most $t-1$ genuine evaluations in any one epoch. For every candidate $k_l\in Z_q$, Lagrange interpolation gives exactly one degree-(t-1) polynomial consistent with those evaluations and with $F_l(0)=k_l$. Since the nonconstant coefficients are uniform, all q candidates remain equally likely. The four polynomials are sampled independently, so the joint view is independent of K\_b. Thus $\Pr[b'=b]=1/2$, in $H_1$, and the real-game advantage is negligible by the hybrid transitions.

\subsection{Proof of Theorem 2: Verifiable Reconstruction}

Game $\mathrm{VerRec}_{\mathcal{A}}(\lambda)$ gives $\mathcal{A}$ the public parameters and allows up to $t-1$ corrupted nodes. $\mathcal{A}$ wins if an honest task node outputs a key different from the setup key or if a malformed share pair is accepted as valid. Channel authentication failures are rejected before VSS verification and cannot influence interpolation.

Suppose the claimed pair for component l and node i differs from the pair generated by the current polynomials but passes (13). The valid pair and claimed pair are then two different openings of the same linear combination of Pedersen commitments. Dividing the two verification equations yields
\begin{equation}
g^{\Delta u}h^{\Delta v}=1_{G},
\end{equation}
where $\left(\Delta u,\Delta v\right)\neq(0,0)$; if $\Delta v\neq 0$, the relation gives $\log_g h=-\Delta u(\Delta v)^{-1}\bmod q$. If $\Delta v=0$, then $\Delta u\neq 0$ and $g^{\Delta u}=1_G$ contradicts $0<|\Delta u|<q$. Therefore, a successful substitution yields an efficient discrete-logarithm solver, which occurs with negligible probability.

Thus, every accepted pair equals the unique current polynomial evaluation, except with negligible probability. With $\lvert\Omega\rvert\ge t$ and distinct identifiers, (14) reconstructs each degree-$(t-1)$ polynomial exactly, including its constant term. If fewer than $t$ valid pairs remain, the protocol aborts and outputs no key. This establishes verifiable reconstruction without relying on an $2^{-256}$ interpolation-guessing argument.

\subsection{Proof of Theorem 3: Proactive Refresh Security}

Game $\mathrm{Pro}_{\mathcal{A}}(\lambda)$ extends $\mathrm{Conf}_{\mathcal{A}}$ by allowing $\mathcal{A}$ to retain local states obtained in all previous epochs. The only additional information relative to the single-epoch game comprises expired genuine shares, expired blinding shares, and expired masks. The challenger enforces the per-epoch bound $|C_e|\le t-1$, current-commitment verification, and secure erasure on honest nodes.

For epoch $e$ and component $l$, renewal samples fresh nonconstant coefficients through $\Delta_{l,e}(x)=xR_{l,e}(x)$. Since $\Delta_{l,e}(0)=0$, the constant term is unchanged. Conditional on the public commitment history, the perfect hiding property of Pedersen commitments keeps the renewed nonconstant coefficients uniformly distributed. The current genuine shares are evaluations of a fresh degree-(t-1) polynomial whose constant term is the original secret. Any set of expired shares from different epochs is therefore a collection of evaluations of different polynomials, not a threshold set for the current polynomial.

Within any single epoch, A still holds fewer than $t$ the current shares, so Theorem $1$ applies. Shares from earlier epochs cannot be inserted into the current verification because the current commitments define different evaluations; a stale accepted pair would again violate binding. Secure erasure prevents an honest node’s current compromise from revealing its earlier states, while confidential renewal channels prevent passive collection of increments. Repeating the mask hybrid argument for each epoch shows that expired masks add only negligible advantages. Hence, cross-epoch accumulation does not improve the adversary’s success probability beyond the single-epoch confidentiality bound.

\section{PERFORMANCE EVALUATION}

\subsection{Chaotic Dynamics and FI Tests}

The bifurcation diagrams and attractors in Fig. 3 and Fig. 4 Visualize the state coverage of 2D-SALCRE. For the tested parameter grid, the states occupy broad regions $[0,1)^2$, with no large contiguous periodic band visible in the reported plots. Fig. 5 shows the perturbation traces. The Lyapunov-exponent, sample-entropy, correlation-dimension, and Kolmogorov-entropy surfaces appear in Figs. S1–S4 in the Supplementary Material; their numerical summaries are consolidated in Table III.

\begin{table}[!t]
\centering
\footnotesize
\setlength{\tabcolsep}{3.5pt}
\setlength{\tabcolsep}{3pt}
\caption{Comparison of the average chaotic indicators}
\label{tab:chaotic}
\begin{tabular}{@{}p{0.137\columnwidth} p{0.137\columnwidth} p{0.137\columnwidth} p{0.137\columnwidth} p{0.137\columnwidth} p{0.137\columnwidth}@{}}
\toprule
System & $\mathrm{LE}_1$ & $\mathrm{LE}_2$ & SE & CD & KE \\
\midrule
2D Salomon \cite{ref25} & 10.6740 & 10.6070 & 2.1557 & 1.9193 & 2.4624 \\
Index-based 2D map \cite{ref32} & 8.2690 & 8.9310 & 2.1560 & 1.9489 & 2.4530 \\
Fractional-order map \cite{ref33} & 1.3820 & 1.5000 & 1.2040 & 1.5610 & 1.3370 \\
2D-CLSS \cite{ref34} & 0.4240 & 1.0540 & 1.7820 & 1.6070 & 1.7820 \\
2D-SALCRE & 15.9441 & 10.5181 & 2.4023 & 1.9345 & 2.5296 \\
\bottomrule
\end{tabular}
\end{table}

The two positive Lyapunov exponents indicate sensitive dependence in the tested real-arithmetic model. Sample entropy is computed using the standard time-series definition \cite{ref36}, correlation dimension and Kolmogorov entropy follow the classical estimation framework \cite{ref37}, and the Lyapunov calculation uses the Jacobian–QR approach \cite{ref35}. The values in Table III support the dynamical characterization of the map, but they are not proof that its quantized output is a cryptographic pseudorandom generator.

\begin{figure}[!t]
\centering
\includegraphics[
  width=1.05\columnwidth,
  trim={0 0 0 0mm},
  clip
]{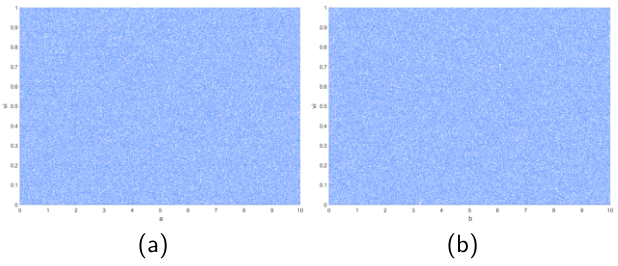}
\caption{Bifurcation diagrams with $b = 5$ and $a = 5$, respectively.}
\label{fig:bif}
\end{figure}

\begin{figure}[!t]
\centering
\includegraphics[
  width=1.05\columnwidth,
  trim={0 0 0 9mm},
  clip
]{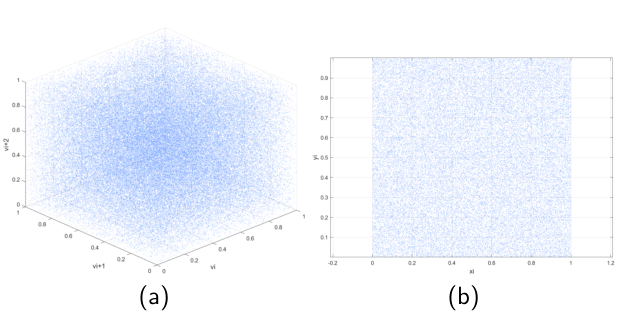}
\caption{Two- and three-dimensional attractors for $a = b = 5$.}
\label{fig:att}
\end{figure}

\begin{figure}[!t]
\centering
\includegraphics[width=1.05\columnwidth,trim={0 0 0 0mm},clip]{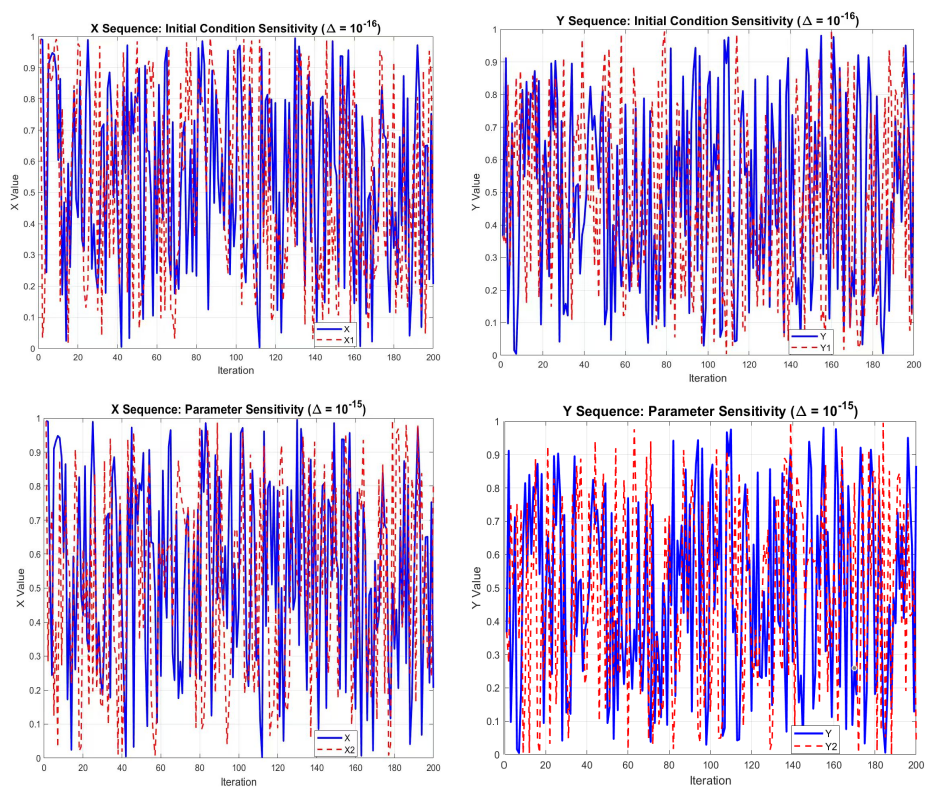}
\caption{Sequence differences under perturbations of the initial values.}
\label{fig:seq}
\end{figure}

The Lyapunov-exponent, sample-entropy, correlation-dimension, and Kolmogorov-entropy surfaces are provided in Figs. S1–S4 in the Supplementary Material. Table IV reproduces the NIST SP 800-22 results reported for the quantized $x$ and $y$ streams \cite{ref38}. Every listed p-value exceeds 0.001. This outcome is consistent with suitable statistical behavior for the tested sequences, but it does not establish unpredictability against an adaptive cryptographic adversary \cite{ref23}, \cite{ref31}.

\begin{table}[!t]
\centering
\caption{NIST SP 800-22 Empirical Results}
\label{tab:nist}
\scriptsize
\setlength{\tabcolsep}{3.5pt}
\renewcommand{\arraystretch}{1.12}
\begin{tabular}{@{}
 >{\centering\arraybackslash}p{0.217\columnwidth}
 >{\centering\arraybackslash}p{0.217\columnwidth}
 >{\centering\arraybackslash}p{0.217\columnwidth}
 >{\centering\arraybackslash}p{0.217\columnwidth}
@{}}
\toprule
Sub-test & p-value (x) & p-value (y) & Result \\
\midrule
Frequency & 1.000000 & 1.000000 & Pass \\
Block frequency & 0.340823 & 0.640346 & Pass \\
Cumulative sums & 0.809385 & 0.668023 & Pass \\
Runs & 0.238000 & 0.454460 & Pass \\
Longest run & 0.791731 & 0.940751 & Pass \\
Rank & 0.188238 & 0.851033 & Pass \\
FFT & 0.112387 & 0.312769 & Pass \\
Non-overlapping template & 0.832584 & 0.269731 & Pass \\
Overlapping template & 0.669004 & 0.159781 & Pass \\
Universal & 0.891423 & 0.686769 & Pass \\
Approximate entropy & 0.949601 & 0.753884 & Pass \\
Random excursions & 0.541108 & 0.977050 & Pass \\
Random-excursions variant & 0.801389 & 0.934674 & Pass \\
Serial & 0.995316 & 0.774357 & Pass \\
Linear complexity & 0.718418 & 0.981115 & Pass \\
\bottomrule
\end{tabular}
\end{table}

Finite-precision period lengths are summarized in Table V. In the reported implementation, 2D-SALCRE shows longer observed periods than the original 2D Salomon map under both tested precisions. Because period measurements depend on quantization, state detection, and trajectory length, these values should be interpreted as implementation-specific empirical results. A deployment must specify its arithmetic format and must test the exact quantized state transition rather than infer security from real-valued dynamics.

\begin{table}[!t]
\centering
\setlength{\tabcolsep}{3pt}
\caption{Observed period lengths under finite precision}
\label{tab:period}
\begin{tabular}{@{}p{0.297\columnwidth} p{0.297\columnwidth} p{0.297\columnwidth}@{}}
\toprule
System & 32-bit single precision & 64-bit double precision \\
\midrule
Original 2D Salomon [25] & approximately $10^{3}$ & approximately $10^{5}$ \\
2D-SALCRE & approximately $10^{7}$ & approximately $10^{11}$ \\
\bottomrule
\end{tabular}
\end{table}

\subsection{Encryption Quality}

The original grayscale experiments cover videographer, House, Airplane, Baboon, Male, and Pentagon at resolutions from $256\times256$ to $1024\times1024$. Fig. 6 Representative plaintext, ciphertext, histogram, and decryption examples for videographer and House, while Fig. 7 Visualizes the horizontal, vertical, and diagonal correlations for an airplane. The complete six-image panels are provided as Figs. S5 and S6 in the Supplementary Material. The corresponding numerical results are given in Tables VI–VIII.

\begin{table}[!t]
\centering
\caption{Information entropy of the original and encrypted images}
\label{tab:entropy}
\scriptsize
\setlength{\tabcolsep}{3.5pt}
\renewcommand{\arraystretch}{1.12}
\begin{tabular}{@{}
 >{\centering\arraybackslash}p{0.297\columnwidth}
 >{\centering\arraybackslash}p{0.297\columnwidth}
 >{\centering\arraybackslash}p{0.297\columnwidth}
@{}}
\toprule
Image & Original image & Encrypted image \\
\midrule
Cameraman $(256\times256)$ & 7.0097 & 7.9972 \\
House $(256\times256)$ & 6.4961 & 7.9973 \\
Airplane $(512\times512)$ & 6.7025 & 7.9993 \\
Baboon $(512\times512)$ & 7.3583 & 7.9994 \\
Male $(1024\times1024)$ & 7.5237 & 7.9998 \\
Pentagon $(1024\times1024)$ & 6.7327 & 7.9998 \\
\bottomrule
\end{tabular}
\end{table}

The encrypted-image entropies are close to the eight-bit maximum. For a grayscale value $m_i$ with empirical probability $\Pr(m_i)$, entropy is computed as
\begin{equation}
H=-\sum_{i=1}^{256} \Pr\left( m_{i} \right)\log_{2}\Pr\left( m_{i} \right),
\end{equation}
where $\Pr(m_i)$ is estimated from the image histogram. High entropy indicates near-uniform gray-value frequencies; it does not exclude a cryptanalytic weakness in the permutation or key schedule.
\begin{figure}[!t]
\centering
\makebox[\columnwidth][c]{%
  \includegraphics[
    width=1.1\columnwidth,
    trim={0mm 0 0mm 0mm},
    clip
  ]{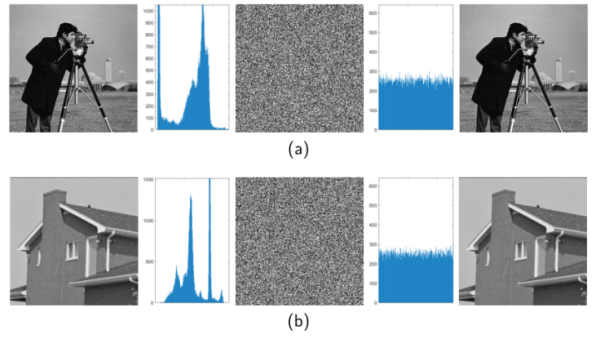}%
}
\caption{Representative encryption, histogram, and decryption results for videographer.}
\label{fig:encres}
\end{figure}

\begin{table}[!t]
\centering
\footnotesize
\setlength{\tabcolsep}{5pt}
\scriptsize
\setlength{\tabcolsep}{5pt}
\caption{Adjacent-pixel correlation coefficients}
\label{tab:corr}
\begin{tabular}{lllllll}
\toprule
Image & \multicolumn{3}{c}{Original} & \multicolumn{3}{c}{Encrypted} \\
 & H & V & D & H & V & D \\
\midrule
Cameraman & 0.9335 & 0.9592 & 0.9087 & 0.0015 & -0.0007 & 0.0001 \\
House & 0.9782 & 0.9529 & 0.9361 & 0.0004 & 0.0005 & 0.0011 \\
Airplane & 0.9663 & 0.9641 & 0.9370 & -0.0005 & -0.0002 & -0.0002 \\
Baboon & 0.8665 & 0.7587 & 0.7262 & 0.0006 & -0.0005 & -0.0008 \\
Male & 0.9774 & 0.9813 & 0.9671 & 0.0007 & 0.0002 & -0.0010 \\
Pentagon & 0.8652 & 0.8592 & 0.7957 & -0.0008 & -0.0010 & -0.0001 \\
\bottomrule
\end{tabular}
\end{table}

Here $H$,, $V$, and $D$ denote horizontal, vertical, and diagonal adjacency. All reported encrypted-image coefficients have magnitudes at most 0.0015, consistent with strong decorrelation in the sampled pixel pairs. Fig. 7 provides the corresponding visual comparison.

\begin{figure}[!t]
\centering
\includegraphics[
  width=\columnwidth,
  trim={0 0 0 9mm},
  clip
]{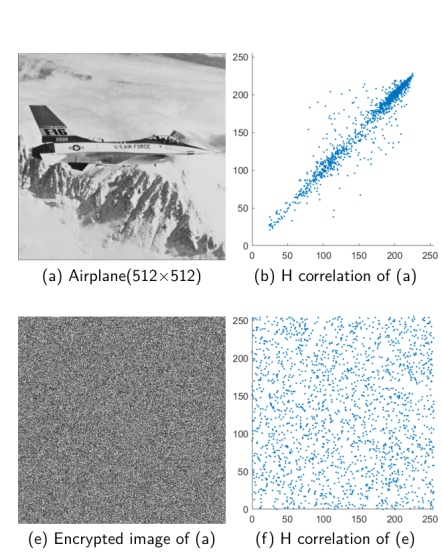}
\caption{Representative adjacent-pixel horizontal correlations before and after encryption.}
\label{fig:corr}
\end{figure}

For two ciphertexts $C_{1}$ and $C_{2}$ obtained from plaintexts
differing at exactly one pixel, NPCR and UACI are defined as
\begin{equation}
\mathrm{NPCR}=\frac{100}{HW}\sum_{i=1}^{H}\sum_{j=1}^{W}D\left(i,j\right),
\label{eq:npcr}
\end{equation}
where $D\left(i,j\right)=1$ if $C_{1}\left(i,j\right)\neq C_{2}\left(i,j\right)$,
and $0$ otherwise, and
\begin{equation}
\mathrm{UACI}=\frac{100}{255HW}\sum_{i=1}^{H}\sum_{j=1}^{W}
\left|C_{1}\left(i,j\right)-C_{2}\left(i,j\right)\right|.
\label{eq:uaci}
\end{equation}

Let $m_{k,r}$ denote the integer number of changed pixels.
$S_{k,r}=\sum_{i,j}\left|C_{1}\left(i,j\right)-C_{2}\left(i,j\right)\right|$
denote the integer accumulated absolute gray-value difference for
$r$-th trial under the $k$-th key. Since each single-pixel test changes
exactly one plaintext pixel, and $m_{k,r}$ and $S_{k,r}$ are integers.
counts. Consequently, every single-trial NPCR value is quantified at
$100/(HW)$ percentage points, and UACI values are similarly constrained.
by integer gray differences.

Table VIII reports the overall mean rather than a single-trial result.
For each image, $10$ independently sampled keys were used. Under each key,
$10{,}000$ independent single-pixel perturbation trials were performed.
by uniformly selecting one pixel and replacing its gray value with a
different value. Thus, each reported value in Table VIII is the average.
of $100{,}000$ trials for that image:
\begin{equation}
\overline{\mathrm{NPCR}}
=\frac{1}{RK}\sum_{k=1}^{K}\sum_{r=1}^{R}
\frac{100m_{k,r}}{HW},
\label{eq:npcr-mean}
\end{equation}
and
\begin{equation}
\overline{\mathrm{UACI}}
=\frac{1}{RK}\sum_{k=1}^{K}\sum_{r=1}^{R}
\frac{100S_{k,r}}{255HW},
\label{eq:uaci-mean}
\end{equation}
where $K=10$ is the number of independent keys and $R=10{,}000$ is
the number of perturbation trials per image per key.

Because the entries in Table VIII are averages over many distinct trials,
nearby values such as $99.6091\%$ and $99.6092\%$ are possible even
though a single-trial NPCR value at $256\times256$ or $512\times512$
cannot take both values. The table should therefore be interpreted as a
statistical summary of repeated experiments, not as one ciphertext pair.
The commonly used random-image references are approximately
$99.6094\%$ for NPCR and $33.4635\%$ UACI. The measured averages in
Table VIII. Close to these references and indicate the strong measured
plaintext sensitivity for the tested cipher. As in \cite{ref23} and \cite{ref31}, we do
not claim that NPCR and UACI alone prove chosen-plaintext security.

\begin{table}[!t]
\centering
\caption{Illustrative share evaluations over $F_{17}$}
\label{tab:share}
\scriptsize
\setlength{\tabcolsep}{3.5pt}
\renewcommand{\arraystretch}{1.12}
\begin{tabular}{@{}
>{\centering\arraybackslash}p{0.12\columnwidth}
>{\centering\arraybackslash}p{0.16\columnwidth}
>{\centering\arraybackslash}p{0.19\columnwidth}
>{\centering\arraybackslash}p{0.45\columnwidth}
@{}}
\toprule
$ID_i$ & $F_1(ID_i)$ & $\tilde{F}_1(ID_i)$ & Role in example \\
\midrule
1 & 9 & 9 & Reconstruction participant \\
2 & 2 & 2 & Reconstruction participant \\
3 & 16 & 1 & Reconstruction participant \\
4 & 0 & 6 & Standby node \\
5 & 5 & 0 & Standby node \\
\bottomrule
\end{tabular}
\end{table}

\subsection{Implementation, MEC emulation, and measured performance}
\label{sec:measured_performance}

\subsubsection{Implementation and MEC Emulation}

The framework was implemented in MATLAB R2024b on Windows 11 Pro (AMD Ryzen 9 9950X3D, 16 cores, 64 GB RAM). Parallel Computing Toolbox workers emulated shareholders with independent roles and local states; the initializer and task node were logically separate entities on the same workstation. Pedersen and colleagues used NIST P-256 with JVM-native java.math.BigInteger arithmetic. Shared-memory channels reproduced logical messages and state transitions, but not wireless/LAN latency, packet loss, physical mobility, or device energy consumption.

Configurations $(n,t) = (5,3)$ and $(20,7)$ were tested, the latter as the primary emulated MEC setting. The four 64-bit components of $K_{full}$ were independently shared over the P-256 scalar field. Therefore, results represent workstation computation and emulated-protocol costs, not physical MEC network measurements.

\subsubsection{Performance Measurements}

Cipher tests used a $512\times 512$ Baboon image; medians were obtained from 1,000 interleaved runs after 20 warm-ups. Cipher timing includes context/keystream setup, transformation, and authentication where applicable, but excludes reconstruction and refresh. The proposed cipher took 74.81 ms, reached 3.50 MB/s, and used 79.09 MB incremental peak RAM; these results do not imply universal performance or security superiority.

Excluding physical network waiting, reconstruction increased from 2,294.32 $(5,3)$ to 6,274.12 ms at $(20,7)$, while refresh at $(20,7)$ took 22,269.16 ms. Pedersen verification consumed 99.97\% and 99.96\% of the reconstruction time, respectively; interpolation took only 0.75 and 2.55 ms. Verification also accounted for 80.47\% of refresh time, identifying group operations as the dominant cost and motivating optimized EC libraries and parallel verification. These measurements do not establish end-to-end real-time performance in a physical MEC deployment.

\begin{table*}[!htbp]
\centering
\caption{Measured Performance of Image Cipher and Key-Management Protocol}
\label{tab:measured_performance}
\footnotesize
\setlength{\tabcolsep}{5pt}
\textbf{(a) Core E2E performance of the image cipher on Edge-PC}

\begin{tabular}{@{}lcccc@{}}
\toprule
Scheme & Resolution & Median encryption time (ms) & Throughput (MB/s) & Incremental peak RAM (MB) \\
\midrule
Proposed cipher & $512\times512$ & 74.81 & 3.50 & 79.09 \\
AES-256-GCM & $512\times512$ & 82.95 & 3.16 & 143.78 \\
ChaCha20-Poly1305 & $512\times512$ & 93.10 & 2.82 & 82.38 \\
\bottomrule
\end{tabular}

\vspace{7pt}
\textbf{(b) Key-management core overhead; times are the mean $\pm$ half-width of the 95\% confidence interval.}

\begin{tabular}{@{}p{0.39\textwidth}ccc@{}}
\toprule
Operation & $(n,t)$ & Time (ms) & Communication \\
\midrule
Key reconstruction, including verification of $t$ shares & $(5,3)$ & $2{,}294.32\pm0.47$ & 912 B \\
Key reconstruction, including verification of $t$ shares & $(20,7)$ & $6{,}274.12\pm4.96$ & 2{,}128 B \\
Proactive Refresh, per epoch & $(20,7)$ & $22{,}269.16\pm8.98$ & 6{,}080 B \\
\bottomrule
\end{tabular}
\end{table*}

\subsection{Robustness Tests}

Robustness was evaluated on complete ciphertext copies rather than on key shares. Salt-and-pepper noise of 1\%, 5\%, and 10\% was added to the encrypted aircraft image. Fig. 8 shows that the decrypted images retain their principal visual structure under the tested noise levels. This behavior concerns ciphertext degradation only; it does not relax the requirement for t valid key shares.

\begin{figure}[!t]
\centering
\includegraphics[width=1.05\columnwidth]{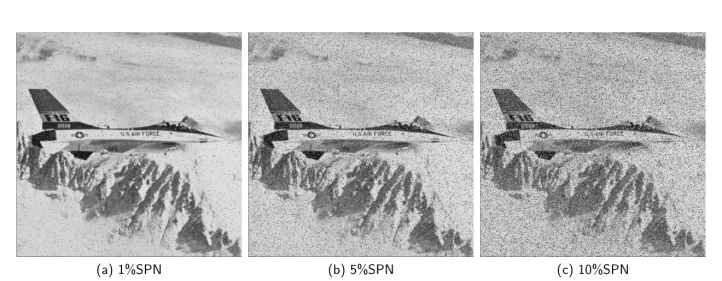}
\caption{Decrypted images under salt-and-pepper noise densities of 1\%, 5\%, and 10\%.}
\label{fig:noise}
\end{figure}

\subsection{Comparison With Representative Schemes}

Table XI compares properties rather than unmeasured running times. Single-node chaotic ciphers provide permutation–diffusion encryption but do not implement distributed threshold recovery. Coded computing schemes protect computation payloads, whereas CHURP and COBRA provide advanced proactive sharing for dynamic committees and BFT services. The proposed combination is narrower and tailored to image-key management: Pedersen verification, epoch renewal, node-specific masks, and a three-stage image cipher.

\begin{figure}[!t]
\centering
\includegraphics[width=1.05\columnwidth]{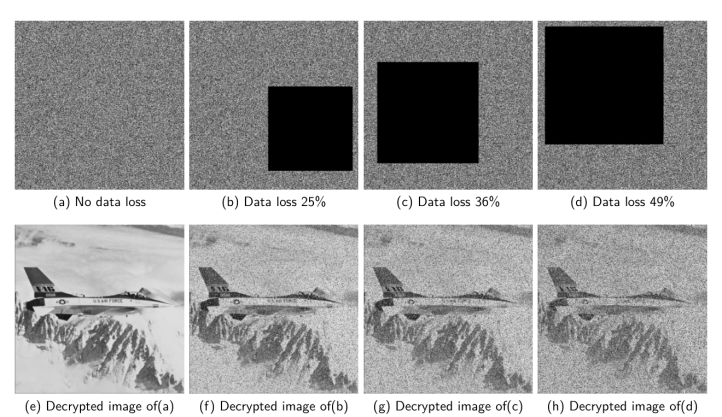}
\caption{Cropped ciphertexts and their decrypted images under different data loss ratios.}
\label{fig:crop}
\end{figure}

\begin{table}[!t]
\centering
\footnotesize
\setlength{\tabcolsep}{3.5pt}
\setlength{\tabcolsep}{3pt}
\caption{Qualitative comparison with representative schemes}
\label{tab:compare}
\begin{tabular}{@{}p{0.142\columnwidth} p{0.142\columnwidth} p{0.142\columnwidth} p{0.142\columnwidth} p{0.142\columnwidth} p{0.142\columnwidth}@{}}
\toprule
Work & Main primitive & Distributed key recovery & Verifiable shares & Proactive renewal & Image cipher \\
\midrule
Yang and Lee \cite{ref3} & Polynomial codes & No; coded payload decoding & Adversarial-result handling & No & No \\
Lai et al. \cite{ref25} & 2D Salomon map & No & No & No & Yes \\
Alawida \cite{ref27} & Cyclic chaotic map & No & No & No & Yes \\
Gao et al. \cite{ref38} & Memristive Rulkov neuron & No & No & No & Video segments \\
Maram et al. \cite{ref17} & Dynamic-committee PSS & Yes & Yes & Yes & No \\
Vassantlal et al. \cite{ref18} & Dynamic proactive VSS & Yes & Yes & Yes & No \\
This work & 2D-SALCRE + Pedersen PSS & Yes & Yes & Yes & Yes \\
\bottomrule
\end{tabular}
\end{table}

\vspace{-8pt}
\subsection{Discussion}

The design retains a trusted initializer for setup and renewal; dealerless key generation and committee migration remain unevaluated. The chaotic mask's pseudorandomness is a heuristic assumption and could be replaced by a standardized generator without changing the Shamir–Pedersen layer. Moreover, dynamical, statistical, and robustness tests characterize the image cipher empirically but do not constitute complete cryptanalysis.

The MEC evaluation uses logical nodes on one workstation and shared-memory communication. It $(n,t) = (20,7)$ does not reproduce hardware heterogeneity, wireless latency, loss, physical mobility, energy use, or large-scale scalability. Future work should retain the exact P-256/Pedersen implementation while testing physical devices and multi-host edge servers, reporting confidence intervals, AEAD and communication overhead, and multi-epoch availability, stale-share rejection, and resynchronization under realistic churn.

Attack simulations exercise malformed-response rejection and epoch transitions; they complement rather than replace formal proofs, and forged-share tests alone do not prove collusion resistance. The formal scope assumes at most $t-1$ corruptions per epoch, confidential and authenticated channels, secure erasure, and current-commitment synchronization. Deployments violating these conditions require revised threat analysis.

\section{Conclusion}

This paper presented an MEC-oriented distributed image-encryption framework combining threshold confidentiality, verifiable reconstruction, and proactive refresh with pixel permutation, nibble-exchange XOR, and bidirectional diffusion. Four independently shared key components, Pedersen commitments, SHAKE256 masks, and zero-constant-term renewal protect and refresh the key state. Game-based analysis establishes protocol guarantees under stated assumptions, while experiments characterize empirical cipher behavior and identify Pedersen verification as the dominant measured key-management cost. The present evaluation remains a single-workstation logical MEC emulation; future work will assess physical mobile/edge deployments, realistic churn and wireless conditions, trusted-initializer removal, and dedicated cryptanalysis.

\bibliographystyle{IEEEtran}
\bibliography{cite}
\end{document}